\documentclass[manuscript,nonacm]{acmart}
\AtBeginDocument{%
  }

\usepackage{graphicx}%
\usepackage{multirow}%
\usepackage{amsmath,amsfonts}%
\usepackage{amsthm}%
\usepackage{mathrsfs}%
\usepackage[title]{appendix}%
\usepackage{xcolor}%
\usepackage{textcomp}%
\usepackage{manyfoot}%
\usepackage{booktabs}%
\usepackage{algorithm}%
\usepackage{algorithmicx}%
\usepackage{algpseudocode}%
\usepackage{listings}%
\usepackage{comment}
\usepackage{url}
\newboolean{showcomments}
\setboolean{showcomments}{true}
\ifthenelse{\boolean{showcomments}}
    {\newcommand{\nb}[3]{
        {\colorbox{#2}{\bfseries\sffamily\scriptsize\textcolor{white}{#1}}}
        {\textcolor{#2}{\sf\small$\blacktriangleright$\textit{#3}$\blacktriangleleft$}}}
     }
    {\newcommand{\nb}[3]{}
     }
\newcommand{\cp}[1]{\nb{Celia}{blue}{#1}}

\newcommand{\ms}[1]{\nb{Marcos}{yellow}{#1}}

\begin{document}

\title{A Framework for Skill Gap Detection and Training Recommendation Using Large Language Models and Reasoning}

\author{Cédric Pruski}
\authornote{Authors contributed equally to this research.}
\email{cedric.pruski@list.lu}
\orcid{0000-0002-2103-0431}
\affiliation{%
  \institution{Luxembourg Institute of Science and Technology}
  \city{Esch-sur-Alzette}
  \country{Luxembourg}
}
\author{Célia da Costa Pereira}
\email{celia.DA-COSTA-PEREIRA@univ-cotedazur.fr}
\orcid{0000-0001-6278-7740}
\affiliation{%
  \institution{Université Côte d’Azur, I3S, CNRS, UMR 7271}
  \city{Sophia Antipolis}
  \country{France}
}
\author{Marcos Da Silveira}
\email{marcos.dasilveira@list.lu}
\orcid{0000-0002-2604-3645}
\affiliation{%
  \institution{Luxembourg Institute of Science and Technology}
  \city{Esch-sur-Alzette}
  \country{Luxembourg}
}
\author{Gabriele Marconi}
\email{Gabriele.Marconi@adem.etat.lu}
\orcid{0000-0002-2957-0870}
\affiliation{%
  \institution{Agence pour le développement de l'emploi}
  \country{Luxembourg}
}
\author{Marie Gallais}
\email{marie.gallais@list.lu}
\orcid{0000-0001-9456-5202}
\affiliation{%
  \institution{Luxembourg Institute of Science and Technology}
  \city{Esch-sur-Alzette}
  \country{Luxembourg}
}
\author{Andrea G. B. Tettamanzi}
\correspondingauthor
\email{andrea.tettamanzi@univ-cotedazur.fr}
\orcid{0000-0002-8877-4654}
\affiliation{%
  \institution{Université Côte d’Azur, I3S, CNRS, UMR 7271}
  \city{Sophia Antipolis}
  \country{France}
}

\renewcommand{\shortauthors}{Pruski et al.}

\begin{abstract}
In a labor market shaped by automation and digital transformation, lifelong learning is essential for employability and workforce resilience. However, two major challenges limit effective upskilling and reskilling: identifying the competencies required for evolving occupations and selecting training opportunities aligned with individual learning needs. Job advertisements, résumés, and course descriptions often contain implicit, ambiguous, or inconsistent references to skills, making competency matching difficult at scale. To address this problem, we propose a hybrid artificial intelligence framework for personalized learning recommendation in workforce development applications. The proposed method combines generative artificial intelligence with symbolic reasoning in two stages. First, large language models enrich job and training documents with concepts from the European Skills, Competences, Qualifications and Occupations classification. To improve semantic consistency and interoperability, we introduce a graph-based disambiguation method that aligns generated annotations with standardized taxonomy concepts. Second, we develop a logic-based recommendation engine that identifies pedagogically relevant training opportunities according to learners’ existing competencies and targeted career paths. The framework follows the “search as learning” paradigm and integrates labor-market relevance criteria into the recommendation process. The approach is evaluated on real-world datasets using a manually annotated corpus and expert assessment from human resource specialists. Results demonstrate that the proposed hybrid artificial intelligence approach improves the accuracy and relevance of competency extraction and training recommendation, supporting scalable lifelong learning and intelligent workforce transition management.
\end{abstract}




\maketitle

\section{Introduction}
\label{intro}

In today's fast-evolving economy, lifelong learning is no longer optional. It is imperative for workers seeking to remain employable and competitive in an increasingly automated and digitalized world \cite{li2022reskilling}. The World Economic Forum estimates that by 2025, 57\% of employees will require significant reskilling and upskilling to keep pace with technological change\footnote{\url{https://www3.weforum.org/docs/WEF_Future_of_Jobs_2023.pdf}}. Across the European Union, the demand for digital competencies is particularly urgent: nine out of ten jobs will require some form of digital literacy\footnote{\url{https://digital-skills-jobs.europa.eu/en/basic-digital-skills}}, yet 44\% of adults still lack basic digital skills\footnote{\url{https://ec.europa.eu/eurostat/web/products-eurostat-news/-/ddn-20231215-3}}. This shift is not limited to highly technical sectors; it spans healthcare, education, manufacturing, and public services, where digital tools and AI are becoming integral. As industries are reshaped by automation and artificial intelligence, new job roles and required competencies emerge at a rapid pace, often outstripping the capacity of formal education systems to keep up. Workers now need to continually assess their relevance in the labor market, identify evolving skill requirements, and engage in targeted learning experiences to remain viable. Upskilling and reskilling are not only necessary for career progression but also essential for job retention, especially for vulnerable groups whose occupations are at high risk of displacement. Moreover, mid-career transitions, once rare, are becoming increasingly common, further reinforcing the need for agile and personalized learning pathways. Without accessible, intelligible tools to guide individuals through this process, many risk falling into long-term unemployment or underemployment. The consequences are not only personal but societal: the digital divide, if left unaddressed, threatens to widen socioeconomic inequality and hinder inclusive economic growth. In response, governments, education providers, and public employment services are beginning to adopt AI-powered solutions for skill assessment, job matching, and training recommendation \cite{oecd2024pes_ai}. These technologies offer the potential to dynamically align individuals' competencies with emerging labor market needs, enabling proactive career planning and continuous learning that is both relevant and effective.

Despite growing institutional efforts and the integration of AI into lifelong learning strategies, two critical challenges continue to hinder individuals from engaging effectively in upskilling and reskilling: first, identifying the most relevant skills to acquire, and second, selecting the most appropriate training resources to develop them. Understanding which skills are truly required for a target role is not always straightforward. Job advertisements, resumes, and training offers often describe competencies inconsistently, sometimes omitting key skills or referencing them implicitly. For example, a job posting for a data analyst might explicitly list Python but only vaguely allude to essential capabilities like data visualization or ethical data handling \cite{musinszki2025analysis}. Research confirms that such inconsistencies and ambiguities are common, making it difficult for individuals to grasp the full scope of skills expected in a given occupation \cite{zhang2022skillspan}. This complexity is further amplified by the dynamic nature of many professions: a mechanical engineer, for instance, may now be expected to understand digital twins or 3D simulation environments, skills that were not part of the standard curriculum \cite{chiarello2021towards} 15 years ago. As a result, workers must continuously reassess and realign their skill profiles to meet evolving job market demands.

The second challenge lies in navigating the vast and fragmented landscape of learning opportunities. Today's learners face an overwhelming array of training options, from Massive Open Online Courses (MOOCs) and professional certifications to informal coaching, workshops, and corporate learning portals. However, these resources often lack contextual guidance regarding their suitability for an individual's current skill set, career goals, and constraints such as time, cost, or learning format. For example, a project manager looking to pivot into data-driven roles may choose a general ``Data Science'' course, only to discover that it focuses predominantly on technical programming, overlooking business analytics or strategic decision-making aspects. Likewise, someone pursuing cybersecurity credentials might take multiple introductory courses without realizing they fall short of employer expectations in terms of depth or recognized certification. In the absence of intelligent filtering mechanisms and personalized support, learners risk wasting time and resources on programs that are either misaligned with their goals, too generic, or at an inappropriate difficulty level. Rather than accelerating professional growth, such mismatches can lead to frustration and stagnation, further underscoring the need for smarter, user-aware learning support systems.

To effectively overcome the dual challenges of skill identification and training selection in lifelong learning, we propose a novel two-step approach that combines the complementary strengths of generative and symbolic AI 
. At the heart of the problem lies a fundamental issue of data heterogeneity: job postings, resumes, and training descriptions vary widely in structure, terminology, and specificity. This semantic inconsistency makes it difficult to compare and align competencies across documents. To harmonize this diversity, our first step focuses on semantic enrichment using Large Language Models (LLMs) to annotate all documents with terms from the European Skills, Competences, Qualifications, and Occupations (ESCO) classification system\footnote{\url{https://esco.ec.europa.eu/en}}. ESCO provides a multilingual and machine-readable taxonomy of skills and occupations, facilitating interoperability between platforms and enabling use cases such as job matching, training recommendation, and workforce planning. While LLMs are adept at extracting implicit and contextually nuanced skill mentions through advanced prompting techniques, they often fail to precisely match the standard terminology used in ESCO. This introduces ambiguity and inconsistency that can degrade downstream reasoning. To address this, we introduce a hybrid method that incorporates graph-based disambiguation and reasoning. By leveraging the structure of the ESCO ontology, we map free-form or approximate outputs from the LLM to their most appropriate standardized ESCO concepts. This graph-based enrichment ensures that annotations across resumes, job ads, and training offers are both semantically aligned and machine-interpretable, laying the foundation for meaningful comparisons.

In the second step, we build a logic-driven recommendation framework that operates over these standardized annotations. Drawing from the formal model of relevance defined in \cite{CholvyPereira2019}, we interpret the learner’s current skills as their knowledge state, their career aspirations as a learning goal, and the available training offers as candidate learning resources. This formulation aligns with the “Search as Learning” paradigm \cite{dagstuhl-reports_Collins-Thompson2017}, where the goal is not merely to retrieve documents, but to support progressive knowledge acquisition. Our system reasons over the ESCO-based profiles to identify training programs that most effectively bridge the skill gap. To ensure practical relevance, the ranking of training opportunities is informed by labor market constraints and contextual factors such as the specificity of skill requirements, curriculum scope, and learner constraints. This dual-AI approach provides a robust and scalable solution for personalized upskilling and reskilling, anchored in real-world semantics and pedagogical relevance.

We validate our methodology through experiments on real-world data, including resumes, job postings, and training offers. The annotation component is evaluated against a manually annotated corpus using dedicated performance metrics, while the recommendation system is assessed through qualitative feedback from human resource experts. This dual evaluation confirms the robustness of our combined generative and symbolic AI approach, offering a scalable and personalized solution to support lifelong learning and career development in an era of rapid change.
\\

The remainder of this paper is structured as follows: Section \ref{sota} provides an overview of related work in the areas of semantic annotation and training recommendation. Section \ref{approach} describes our proposed methodology, beginning with the generation of semantic annotations using hybrid AI techniques, followed by our logic-based framework for personalized training recommendation. Section \ref{expe} outlines the experimental setup, including the datasets, evaluation protocol, and results. Finally, Section \ref{conc} concludes the paper by summarizing the main contributions and highlighting avenues for future research.

\section{Related Work}
\label{sota}
This section surveys existing literature pertinent to the key components of this work. Specifically, it reviews advancements in Large Language Model (LLM)-generated semantic annotations, a field crucial for understanding how AI can be leveraged to interpret and tag document content with structured concepts. Concurrently, we examine the landscape of training recommender systems, particularly those that incorporate paradigms such as ``Search as Learning," to contextualize the innovative aspects of the proposed framework. By discussing these relevant areas, we aim to highlight the current state of research and underscore the unique contributions of our dual-focused approach.

\subsection{LLM generated semantic annotations}
Identifying skills from diverse textual sources such as resumes, job offers, and training descriptions is a crucial task for enabling accurate semantic annotations, particularly when aiming to align with taxonomies like ESCO. This task presents significant complexity, as skills can be explicit or implicit, vary in type (e.g., technical, soft, analytical), and their identification can be influenced by the document type and annotator perspective.

Traditional approaches to skill extraction often rely on ontology-based skill matching \cite{sibarani2017ontology,florea2018software}. While foundational, these methods typically struggle with the identification of implicit skills and exhibit limited adaptability to the rapidly evolving demands of the job market. Automated systems in this domain face inherent challenges, including the scarcity of large, well-annotated datasets \cite{clavie2023large} and the slow pace of adaptation to dynamic market changes, especially concerning the constant evolution of real-world knowledge graphs.

More advanced methodologies have increasingly leveraged sophisticated Natural Language Processing (NLP) techniques. Skill embeddings and topic modeling represent a significant step forward, with techniques like Word2Vec \cite{botov2019mining} and sentence embeddings \cite{trescak2023jobiq} improving skill matching by effectively capturing semantic relationships between terms. Supervised models, notably those employing BERT-based Named Entity Recognition (NER) techniques \cite{cao2021skill,zhang2023escoxlm}, have further enhanced extraction accuracy. However, these models are heavily dependent on extensive labeled datasets and necessitate frequent retraining to maintain performance in dynamic environments.

The advent of Large Language Models (LLMs) has introduced new paradigms for skill extraction. Approaches like SkillGPT \cite{li2023skillgpt} refine skill identification by vectorizing ESCO concepts, although their output often still requires human validation. Recent work has explored the utility of in-context learning with LLMs, aiming to mitigate the reliance on large, manually annotated datasets characteristic of traditional supervised methods. While skill extraction is commonly framed as a sequence labeling task using BIO tagging, the in-context learning approach leverages the few-shot capabilities of LLMs to extract skills without fine-tuning \cite{nguyen2024rethinking}. Although not consistently surpassing supervised models in raw performance, this method demonstrates greater robustness in handling syntactically complex skill expressions.

Further advancements in LLM-based skill extraction include strategies for data augmentation and performance enhancement. For instance, \cite{ul2024improving} proposes a data augmentation and embedding manipulation technique to improve soft skill extraction, specifically addressing the challenges posed by limited annotated data and long entities. Their method utilizes pre-trained LLMs for synthetic data generation and an Embedding Manipulation (EM) technique, achieving a notable 6.52\% F1 improvement for soft skills on benchmarks like SKILLSPAN. Addressing data annotation challenges, \cite{decorte2023extreme} introduce an end-to-end approach that leverages LLMs to automatically generate synthetic training data grounded in the ESCO ontology. This work employs contrastive learning and augmentation to optimize skill name and sentence representation in a shared embedding space, contributing a substantial dataset of 138K skill-sentence pairs.

For a more specialized focus, some research directly tackles the complexities of job advertisements and curriculum documents. Malandri et al. \cite{malandri2025skillmo} introduced a pipeline for efficiently extracting and standardizing skills from job advertisements. Their methodology integrates a fine-tuned BERT model for initial text filtering, followed by LLMs with prompt engineering for explicit and implicit skill extraction, and subsequent standardization against ESCO via a vector store, achieving an overall precision of 79\%. Similarly, \cite{herandi2024skill} propose fine-tuning a specialized Skill-LLM alongside a lightweight model, demonstrating superior precision and quality in skill extraction compared to state-of-the-art baselines on a benchmark dataset. In the context of curriculum analysis, \cite{xu2025course} systematically evaluated four text alignment strategies, including LLM-based and traditional NLP approaches, for skill extraction from curriculum documents. Their study, utilizing a human-LLM collaborative evaluation framework on a stratified sample of 400 texts, found that retrieval-augmented generation (RAG) consistently outperformed other strategies for curricular analytics. Lastly, \cite{kavargyris2025escox} describes a tool for extracting both skills and occupations, assigning relevant ESCO and ISCO codes, though a formal validation against reference datasets is noted as a future requirement.

These existing works highlight the continuous progress in skill extraction and standardization, particularly with the rise of LLM-based methods. However, the inherent complexity of identifying implicit skills, the dynamic nature of job markets, and the challenge of consistently achieving high precision and robustness across diverse document types and skill nuances underscore the ongoing need for adaptable and scalable approaches.

\subsection{Training recommender systems}
In general, one study for two main reasons: (1) to acquire useful knowledge that will help us find a job that matches our wishes and aspirations, or (2) to improve and perfect our skills, taking into account our future career development needs. Despite this, very little literature on recommender systems for educational purposes addresses this problem in a combined way.

Recommender systems for education utilize various techniques to suggest relevant training programs by analyzing user preferences, learning behaviors, and skill gaps \cite{kamal2024recommender}. Collaborative filtering methods personalize course rankings based on user interactions and preferences; however, they often suffer from data sparsity and cold-start issues, making them less effective for new users or niche topics \cite{vaidhehi2019enhanced}. Classification and clustering techniques categorize learners into groups based on profiles, prior knowledge, or learning patterns, enabling tailored recommendations but requiring substantial labeled data for training and validation \cite{isma2020autonomous,asadi2019developing}. Expert systems apply rule-based logic to rank courses according to predefined pedagogical and industry-specific criteria, ensuring transparency and interpretability but lacking adaptability to evolving learner needs \cite{goodarzi2012educational}. 
More advanced approaches, such as semantic analysis, can also improve the ranking of courses to be proposed by a recommendation system. In~\cite{ma2017course}, the authors propose a method to help students find courses when they have little information about them. In particular, the authors address the case where the course content found only partially matches the content sought. They then propose a semantic similarity approach that models course descriptions as documents and uses a pipeline combining TF-IDF, Word2Vec and Doc2Vec to create vector representations.
Urdaneta-Ponte and colleagues propose an approach that combines ontology and machine learning techniques with the aim of grouping related jobs based on the similarity of the skills they require, in order to make lifelong learning recommendations to professionals based on their current and related skills~\cite{Urdaneta-Ponte2021}. Other hybrid methods that combine collaborative filtering with semantic analysis or expert-driven logic have been explored to improve recommendation accuracy, mitigate cold-start problems, and ensure a balance between personalization and explainability. For example, a hybrid recommendation system (RS) has been developed that combines Collaborative Filtering and Content-Based Filtering, leveraging multiple criteria related to both student and course information to recommend the most suitable courses. The optimal RS configuration, including the most relevant criteria and the best parameter settings is then identified thanks to the use of a Genetic Algorithm~\cite{ESTEBAN2020}. 
Wang and colleagues instead, proposed in~\cite{Wang2020}, a framework named Demand-aware Collaborative Bayesian Variational Network (DCBVN), that uses Bayesian inference to extract interpretable skill representations and learn individual career development needs, enabling personalized training course recommendations through an adapted collaborative filtering algorithm. In \cite{Iorzua_Moses_Eke_Agushaka_Kwaghtyo_Godswill_2025}, the authors present the result of a study of machine learning-based course recommendation systems, aimed at helping learners make academic and professional choices tailored to their backgrounds, preferences and learning histories. It covers studies published between 2017 and 2024 from seven databases, examining data sources, feature engineering techniques, machine learning models used, as well as optimization methods, evaluation metrics and educational contexts of deployment.

These advancements contribute to more dynamic and adaptive learning recommendation systems, catering to diverse educational backgrounds and evolving skill demands.
However, has we could notice, most existing work falls into two main groups: \emph{career recommendation systems} and \emph{course recommendation systems} and this a shortcoming of these approaches as they do not explicitly take into account the fact that, in general, students take courses to acquire useful knowledge that will help them find a job that matches their wishes and aspirations. Employees, on the other hand, attend training courses to enhance and improve their skills, taking into account their future career development needs. Very little work on recommender systems for educational purposes addresses this problem in a combined way, i.e. by taking into account (1)  the wishes of the student, job-seeker or employee, (2)  the courses available and (3) the job offer. 


A recent work proposing interesting and sensible bases for combining these three aspects has been proposed by Frej \emph{et. al} in~\cite{FrejDMBK2024}. 
After describing a number of properties that these systems should satisfy (explicability, sequential processing, unsupervised approach, and alignment with market and user goals), the authors propose an interesting approach to course recommendation systems that takes into account the changing skills required in the job market. The proposed prototype uses large linguistic models to extract skills and reinforcement learning to optimize market fit.

The approach we are presenting here is in line with Frej's proposal. Indeed, our approach combines LLMs for resumes, job and training description annotation with a logic-based framework to infer missing skills and recommend targeted training. Unlike fixed-category models, it enables dynamic skill gap analysis by integrating generative text understanding with rule-based reasoning. This hybrid AI method enhances explainability, adapts training recommendations beyond static ontologies, and improves scalability by reducing reliance on labeled datasets. By merging symbolic inference with generative AI, our approach bridges the gap between static ontologies and dynamic, AI-driven upskilling strategies.

\section{Hybrid AI for Skill Annotation and Training Recommendation}
\label{approach} 

\begin{figure}[ht]
    \centering
    \includegraphics[scale=0.38]{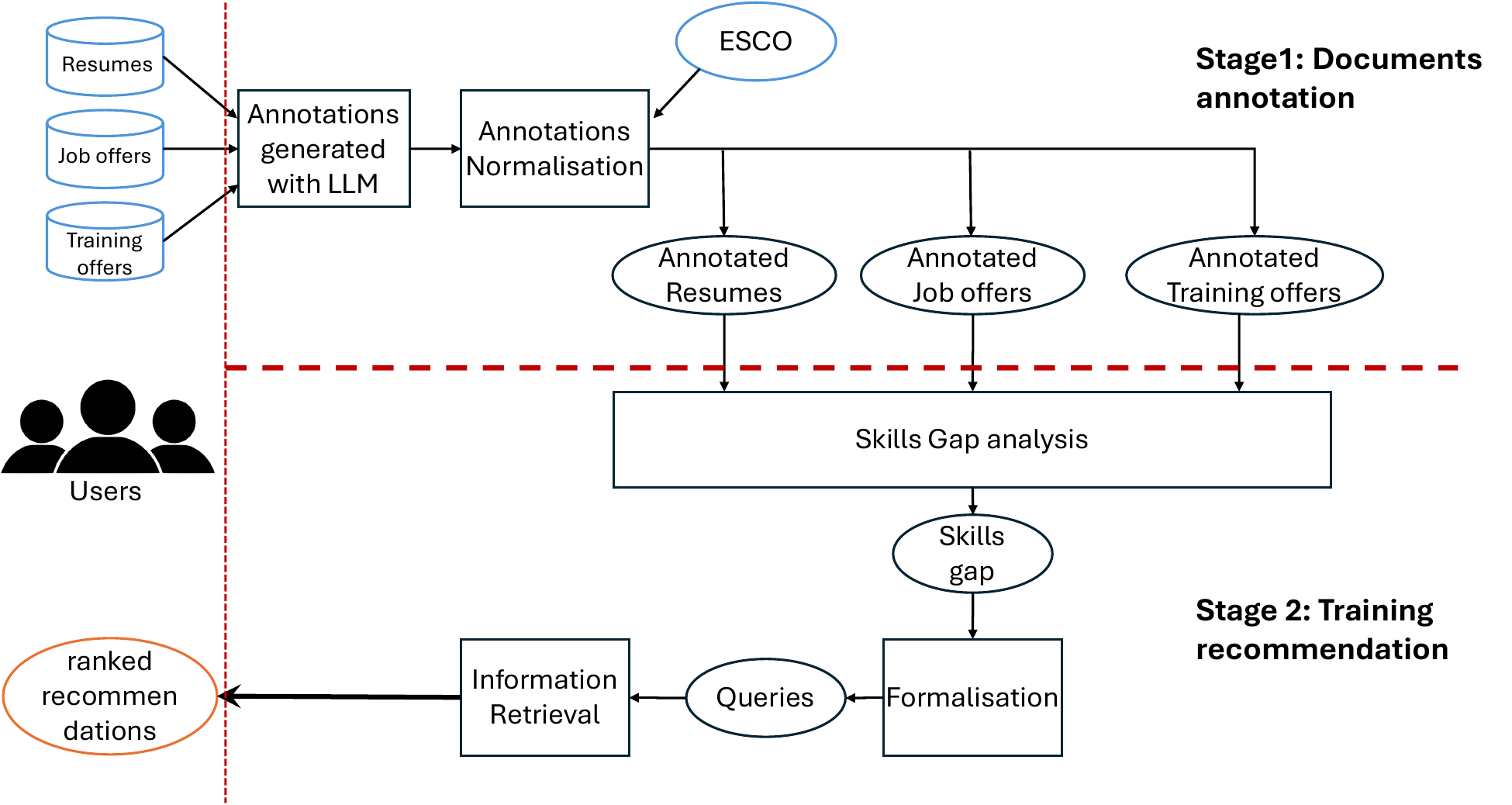}
    \caption{General approach}
    \label{fig:app}
\end{figure}

Our approach goes further than applying natural language processing \cite{bothmer2022investigating}, it lays on a two-stage method: one to identify skill gaps between a resume and a job description, and one to recommend suitable training programs based on a set of training description. In the first stage (Stage 1, Fig. \ref{fig:app}), we employ generative AI, using LLM and a normalisation algorithm to annotate resumes, job postings, and training descriptions with ESCO concepts. In the second stage (Stage 2, Fig. \ref{fig:app}), a logic-based framework identifies the missing skills based on the annotations produced at stage 1, and selects relevant training options to address them. This ensures personalized and targeted training recommendations aligned with individual career goals.

\subsection{Documents Annotation}
\label{annotation}
As evoked, our training recommendation approach critically depends on the accuracy and relevance of the ESCO annotations. In our context, an annotation means the correct association of ESCO concepts to the textual content of job descriptions, resumes, and training offers. Drawing inspiration from recent advances in skill extraction using large language models \cite{zhang2022skillspan, clavie2023large}, to annotate the documents, we propose a two-step hybrid methodology that combines the strengths of generative AI with knowledge engineering principles. As detailed in Section~\ref{llms}, this approach is designed to generate high-quality, semantically rich annotations that serve as the foundation for downstream reasoning and recommendation tasks.

\subsubsection{Skills annotations generation via LLMs}
\label{llms}
Before prompting the LLM to generate ESCO annotations, we apply a dedicated preprocessing phase to extract only the most relevant content namely, the segments of the document that explicitly or implicitly reference skills. This step is crucial to reduce noise and focus the LLM's attention on semantically meaningful content, thereby improving annotation accuracy. Our approach primarily leverages the structural characteristics of the document to guide this extraction. For instance, in job postings and resumes, sections such as ``Responsibilities'' or ``Required Skills'' are prioritized, while less relevant portions like company descriptions, legal disclaimers, or generic metadata are filtered out. Similarly, for training descriptions, we target curriculum overviews, learning objectives, and module outlines. By systematically identifying and isolating these structurally significant segments, we streamline the input to the LLM, ensuring that the prompt context is concise and skill-centric. This preprocessing step not only enhances the relevance of the annotations produced but also reduces computational overhead and improves interpretability in downstream reasoning tasks.

The generation of ESCO-based semantic annotations from heterogeneous documents is the cornerstone of the first step in our approach. Following the preprocessing phase that extracts skill-relevant segments based on structural and contextual cues, we employ LLMs to enrich job offers, resumes, and training descriptions with standardized ESCO skill terms. Due to the variation in linguistic style, purpose, and granularity across these document types, we adopt task-specific prompting strategies, a method increasingly shown to enhance LLM performance on classification and extraction tasks by aligning model behavior with domain expectations \cite{reynolds2021prompt, zhou2022least}.

For each document category, we design a dedicated instruction-based prompt that guides the LLM through a chain-of-thought (CoT) reasoning process \cite{wei2022chain}. CoT prompting has demonstrated effectiveness in improving factual consistency and interpretability in multi-step inference tasks, particularly when reasoning over implicit knowledge as is often required in identifying unstated but contextually implied skills in professional documents. Each prompt instructs the model to extract technical and soft skills from the input text, ground them in the ESCO ontology, and return a structured JSON object containing: (i) the skill mention, (ii) the corresponding ESCO concept (or ``not found''), (iii) the source sentence, and (iv) the model's reasoning path. This level of interpretability is essential both for validating annotation quality and for enabling downstream explainability in training recommendations.

While a unified ontology like ESCO enables semantic interoperability, the linguistic and structural differences among job offers, training descriptions, and resumes necessitate distinct treatment during annotation. These documents differ not only in their communicative goals and syntactic patterns, but also in the type of knowledge they encode ranging from \textbf{task expectations} (job offers), to \textbf{instructional objectives} (training), and \textbf{self-reported experiences} (resumes). In cognitive terms, each document type reflects a different perspective in the skill supply-demand-learning triad, and therefore requires tailored interpretive strategies to extract and normalize relevant competencies.

\begin{figure}[ht]
    \centering
    \includegraphics[scale=0.5]{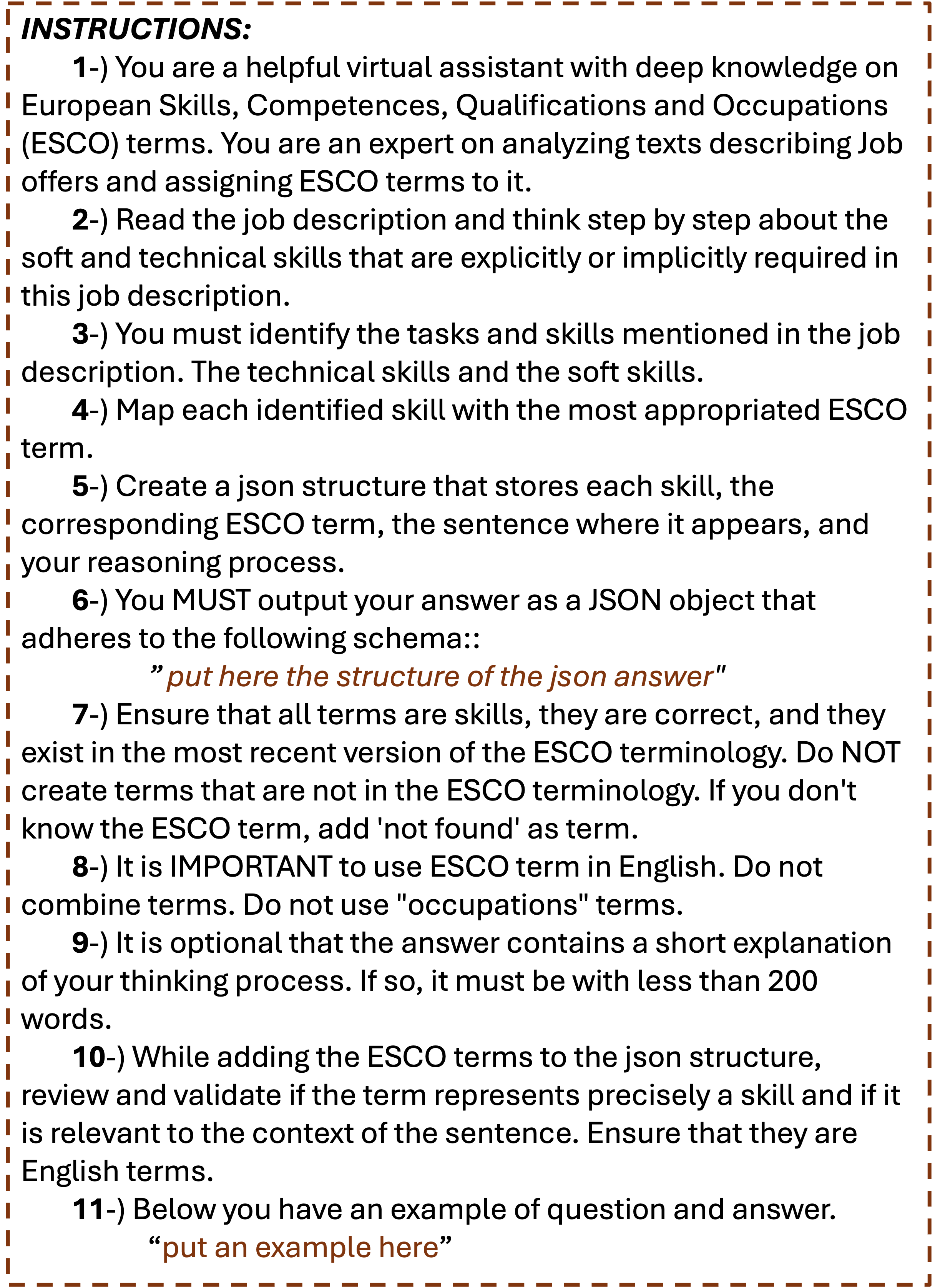}
    \caption{Prompts used to interact with the LLM}
    \label{fig:prompt}
\end{figure}

Our prompt design reflects these differences through task-specific instruction tuning, which recent studies show to significantly improve model performance in information extraction tasks from heterogeneous text sources \cite{mishra2022cross}. In job offers (see Fig. \ref{fig:prompt}), the prompt focuses on task-oriented language, emphasizing verbs and noun phrases indicating responsibilities or desired outcomes. For training descriptions, the model is instructed to identify pedagogical affordances, such as instructional goals, prerequisite skills, or expected competencies. In resumes, the prompt is tuned to infer achieved skills, often implied through action verbs, project descriptions, or tool mentions requiring a stronger layer of contextual reasoning to map free-form text into formal representations.

Moreover, by explicitly requiring step-by-step reasoning through CoT prompting \cite{wei2022chain}, we mitigate the risk of hallucination and reinforce semantic alignment. CoT has been shown to significantly improve extraction precision when the output must be both accurate and explainable. This is particularly important in our context, where misclassification of skills could undermine downstream recommendation tasks. Each prompt includes consistency constraints to avoid non-skill terms, non-English outputs, or outdated ESCO concepts, ensuring both syntactic and ontological validity.

By tailoring the prompts to the communicative intent and linguistic features of each document type, while guiding the model through structured reasoning, we aim to improve the semantic accuracy, interpretability, and suitability of the resulting annotations for symbolic reasoning in stage 2 of our approach.

\subsubsection{Annotation normalization}
\label{ke}
In our preliminary studies, we observed that the annotations produced by LLMs exhibit important limitations in the context of controlled vocabularies such as ESCO. Specifically, while LLMs can identify relevant skills from input text with fluency, the extracted terms often approximate, but do not precisely match, the standardized nomenclature of the ESCO taxonomy. For example, a model such as OpenAI's GPT may generate ``Programming with Python'' instead of the correct ESCO term ``Python (computer programming)''. Although such discrepancies can be easily interpreted and corrected by a human expert familiar with ESCO, automated systems lack the contextual awareness and domain knowledge to resolve them reliably, which hinders downstream symbolic reasoning.

This limitation arises from the general-purpose nature of LLMs, which are trained to optimize for plausible and coherent natural language generation rather than ontological accuracy or terminological consistency \citep{bender2020climbing}. As a result, they often generate paraphrased expressions, compound variants, or surface-level descriptions that diverge from formal taxonomy entries. Moreover, LLMs do not have explicit access to the hierarchical structure and lexical constraints of knowledge graphs like ESCO, making it difficult for them to disambiguate between closely related or nested concepts \citep{logan2019barack, wang2021kepler}. These findings are consistent with broader evidence showing that while LLMs perform well on open-ended tasks, they frequently struggle with tasks requiring precise alignment to structured, symbolic knowledge bases \citep{ji2023survey}. Consequently, post-processing techniques such as graph-based disambiguation are necessary to reconcile LLM outputs with the strict semantics of standardized skill taxonomies.\\

To align a generated term with the most semantically appropriate ESCO concept, we employ a two-step algorithm that leverages both dense vector embeddings and domain-specific graph-based disambiguation. 

To align the skills extracted by the LLM with the standardized ESCO taxonomy, a ranked similarity-based refinement procedure was applied. Although the LLM-generated skill labels are often semantically related to ESCO concepts, they do not always correspond exactly to existing entries. To address this, vector-based semantic representations were employed to retrieve the five ESCO skills exhibiting the highest semantic similarity to each LLM-derived annotation. Sentence embeddings were computed for all LLM outputs and compared with precomputed embeddings representing the complete set of ESCO skill entries. Since ESCO is modeled according to the SKOS framework, the matching process incorporated all available label types, including prefLabel, altLabel, and hiddenLabel.

For each ESCO skill, we independently embedded its preferred label, alternative labels, and hidden labels, thereby capturing the full lexical variability present in the taxonomy. This comprehensive embedding strategy allows us to maximize the likelihood of capturing semantically equivalent expressions, even when surface forms differ. The similarity between the LLM-generated annotation and the ESCO skill candidates was then computed using cosine similarity in the embedding space.

In this work, we employed the OpenAI API (gpt-4o) to generate the embeddings, due to its demonstrated effectiveness in capturing semantic relationships across a wide range of natural language expressions. This embedding-based matching step acts as a semantic alignment layer, bridging the gap between the generative flexibility of LLMs and the strict terminological precision required for symbolic reasoning over the ESCO ontology.


While the embedding-based approach provides a practical means of identifying semantically related ESCO concepts, it also introduces ambiguity, particularly in cases where multiple skills share similar lexical or semantic features. This limitation is inherent in general-purpose embedding models, which prioritize surface-level semantic similarity over domain-specific context. For instance, when attempting to map the LLM-generated annotation ``Dockerfile creation'' using cosine similarity, the nearest ESCO term retrieved was ``footwear creation process'', a clearly irrelevant concept. Such mismatches underscore the risk of relying solely on distributional semantics in specialized domains, where subtle contextual cues are critical for disambiguation.
To address this challenge, we incorporate a graph-based disambiguation step that leverages the structured relationships encoded in the ESCO ontology specifically, the linkage between occupations and the skills they typically require. By constraining candidate ESCO terms to those associated with the target occupation, we reduce the likelihood of spurious matches and enhance the contextual precision of the annotation. This hybrid approach, combining semantic similarity with ontological reasoning, significantly improves the reliability of the skill-to-concept alignment. The selection process of the occupations is generic and based on a statistical approach. We use the most frequent occupations linked to all ESCO candidates extracted from the text. For the ``Dockerfile creation'' example, assuming that 5 skill candidates were proposed by the similarity algorithm, including ``manage containerization" and ``footwear creation process". The first is essential for the occupation ``ICT change and configuration manager'' and the second is essential for the occupation ``Footwear designer''. If ``ICT change and configuration manager" is frequently linked to the other extracted skill candidates, then the skill candidate ``Dockerfile creation'' is placed higher in the rank of candidates. Contrarily, if the skill candidate ``footwear creation process'' is the only skill linked to ``Footwear designer'', thus this skill candidate is ranked lower. Among the 5 skill candidates, we select only the best ranked one as it is the most contextually relevant candidate. \\

This hybrid method effectively combines local semantic similarity from embedding space with global contextual coherence from the ESCO knowledge graph, thereby improving annotation precision in the presence of lexical ambiguity or approximate term generation by language models.


\subsection{Logical Formalism for Retrieving Relevant Training Offers}

To achieve the goal of recommending training programs that supply individuals' skill gaps, we adapted the framework from~\cite{CholvyPereira2019} for modeling our problem as a search-as-learning task.

\emph{Search as Learning} (SAL)~\cite{dagstuhl-reports_Collins-Thompson2017} is an emerging field focused on designing search systems that go beyond traditional information retrieval (IR) by supporting complex learning tasks. Unlike standard IR, which prioritizes relevance, SAL also considers knowledge acquisition, requiring representations of (i) the user's current knowledge, (ii) their learning goals, and (iii) a measure of knowledge gain from retrieved documents.

We propose a formalization of our problem (i.e., help users find training offers allowing them to fill their knowledge gaps) as a SAL task where the users are the \emph{job seekers} represented by their \emph{resumes}---the current skills of the job seeker constitute the \emph{user's knowledge state}; the available \emph{training offers} correspond to the documents---represented by the skills they enable to be acquired; and the set of \emph{required skills} associated to a job constitutes a learning goal of the user.
We adopt the logical formalism proposed in~\cite{CholvyPereira2019} to measure the usefulness of a document for a user based on their knowledge state and their learning goals.

In the following, we describe the adaptation of the original logical framework and its implementation to recommend trainings.

\subsubsection{User's Current and Required Skills}

A propositional language is sufficient to capture all the elements of the problem at hand. Therefore, the bases for adapting the formalism proposed by~\cite{CholvyPereira2019} to our context include:


\begin{itemize}

\item $A$: a set of atomic propositions representing skills.

\item $L$: a propositional language such that $A \cup \{\top, \bot\} \subseteq L$,
and, $\forall \phi, \psi \in L$,
$\neg \phi \in L$,
$\phi \wedge \psi \in L$,
$\phi \vee \psi \in L$.
In addition, $\phi \Rightarrow \psi \in L$, as a syntactic equivalent of $\neg\phi \vee \psi$.

\item $L_G$: a subset of language L used to represent learning goals, i.e., required skills for a specific job.
\end{itemize}

Let $u$ be a user representing a job seeker with a given knowledge state.

\begin{itemize}

\item User $u$ has a set of jobs they would like to apply to (goals), $G_u=\{g_1,..,g_n\}$, each goal $g_i$ being a conjunction of positive literals of language $L_G$ representing the required skills for that job. 

\item User $u$ has a belief base $B_u$ composed of two subsets $B_u^W$ and $B_u^G$.

\begin{itemize}

\item $B_u^W$ is the set of formulas from $L \setminus L_G$ which represents the current knowledge state of $u$, i.e., the skills currently possessed by the user.

\item $B_u^G$ is a set of formulas of $L$ that represents the user's beliefs about the different ways to achieve their goals. It is defined as follows:
for each $g \in G_u$ there are $n_{g}$ ($n_{g} \geq 1$) formulas in $B_u^G$ of the form:  
$premise^1(g) \Rightarrow g$, \ldots,  $premise^{n_{g}}(g) \Rightarrow g$, 
where each $premise^k(g)$ is a conjunction of positive literals of $L \setminus L_G$ representing the skills required to apply to job $g$---the $k^{th}$ premise of $g$.

\end{itemize}

\item Hierarchical relations between skills, as provided by the ESCO taxonomy, correspond to implications (if $a$ and $b$ are skills and $a \sqsubseteq b$, this translates into $a \Rightarrow b$).

\item A training offer is represented by a conjunction of literals.

\end{itemize}

The necessary skills not yet acquired by the user $u$ but required to achieve the goal $g$, $Missing(B_a,g)$, is defined as follows~\footnote{In propositional logic, $ \phi \models \psi$ means that $\psi$ is a logical consequence of $\phi$.}:
\begin{equation}\label{missing}
Missing(B_u,g) = \bigwedge_{l: l \in premise(g)~and~B_a \not\models l} l
\end{equation}

A missing skill associated to a job offer (a goal) is then the conjunction of all the skills needed to successfully apply for that job (achieve that goal), and only those ones. 
\subsubsection{Retrieval of Relevant Training}
We measure the usefulness of a training offer for a user by taking into account: (i) the number of required skills that the training offer makes it possible to achieve, (ii) the reduction in gap with respect to the different required skills, in the user's state of knowledge, and also (iii) the presence of superfluous content in a training offer. 
Therefore, the usefulness of a training offer (represented by a conjunction of skills) for a user represents the extent to which it can help the user to acquire the missing skills required for the job offers.

Let $\varphi$ (a conjunctive formula) represent a training offer. We define:
\begin{itemize}
\item $\mathrm{NSkills}(B_u,\varphi) = \{l~ positive ~ literal~of~L \setminus L_G:  B_u \cup \varphi \models l\}$

\item  $N_{r}(\varphi) = \Sigma_{g \in G_u} |\mathrm{NSkills}(B_u,\varphi) \cap Missing(B_u,g)|$
\item $N_m(\varphi)= \Sigma_{g \in G_u}  |Missing(B_u,g) \setminus \mathrm{NSkills}(B_u,\varphi)|$
\item $N_{nr}(\varphi) =  |\varphi \setminus \cup_{g \in G_u} Missing(B_u,g)|$
\end{itemize}

$\mathrm{NSkills}(B_u,\varphi)$ is the set of all new skills that are deducible after user $u$ (the job seeker) has completed the training $\varphi$, i.e., after adding $\varphi$ to $B_u$.
$N_{r}(\varphi)$ counts the required skills acquired through training $\varphi$. These are the skills that are common to $\mathrm{NSkills}(B_u,\varphi)$ and to the missing skills. The larger the $N_{r}(\varphi)$, the more $\varphi$ reduces the skills missing to achieve the required skills.
$N_m(\varphi)$ counts the missing skills which are not acquired after the training $\varphi$ i.e. which are not in $\mathrm{NSkills}(B_u,\varphi)$. Notice that $N_m(\varphi) = \Sigma_{g \in G_u} |Missing(B_u,g)| - N_{r}(\varphi)$. Therefore, if $N_{r}(\varphi)$ increases, $N_m(\varphi)$ decreases.
$N_{nr}(\varphi)$ counts skills that are not required but have been acquired thanks to $\varphi$, i.e. skills that are not among the missing skills. Adding them is therefore not useful to achieve the required skills.

The set of required skills that training offer $\varphi$ enables user $u$ to achieve is:
$$ \mathrm{LG}_{B_u,G_u}(\varphi) = \{g \in G_u, B_u \not\models g ~and~ B_u \cup \varphi \models g\}$$
We use $\mathrm{LG}(\varphi)$ when there is no ambiguity.

\subsubsection{Usefulness of Information}
The definition of the usefulness measure\footnote{Such a degree should be noted $U_{B_u,G_u}(\varphi)$ but we will note it $U(\varphi)$ when there is no ambiguity.} $U$ of a training offer $\varphi$ for user $u$ is as follows:
\begin{equation}\label{eq:usefulness-adapted}
\textstyle U(\varphi) = \frac{1}{|G_u| + 1}\left[|\mathrm{LG}(\varphi)| + \frac{N_{r}(\varphi)}{N_{r}(\varphi) + N_m(\varphi) + \frac{N_{nr}(\varphi)}{N_{nr}(\varphi) + 1}}\right]
\end{equation}

$N_{r}(\varphi)$ quantifies the skills acquired from $\varphi$ that are useful to the agent, while $N_m(\varphi)$ quantifies the lack of useful skills among those proposed by $\varphi$ and, finally, $N_{nr}(\varphi)$ quantifies the disturbance caused to the agent by the unexpected and useless skills proposed by $\varphi$.



Given a resume, from which the set of skills $B_u$ of job seeker $u$ is extracted, we can compute the usefulness of a training offer $\varphi$ with respect to the job offers $g \in G_u$ the job seeker might be interested in.
Algorithm~\ref{algo} explains in detail how the various elements based on which usefulness is computed are obtained.

Algorithm~\ref{algo} uses the implications extracted from the hierarchy of the ESCO terminology to evaluate the logical entailment relation $\models$ and, thus, to infer the knowledge gap (the ``missing skills'') for a job seeker.

\begin{algorithm}[t]
\caption{This is how the various elements that define the usefulness of the training offers for a job seeker (i.e., a resume) are computed.}
\label{algo}
\begin{algorithmic}
\Require The set $B_a = \{s_1, s_2, \dots\}$ of skills in the resume, a set of training offers $\Phi = \{\varphi_1, \varphi_2, \dots\}$, a set of job offers $G = \{g_1, g_2, \dots \}$ to which the job seeker would like to apply.
\Ensure $N_r(\varphi)$, $N_m(\varphi)$, $N_{nr}(\varphi)$, $|LG(\varphi)|$, for all $\varphi \in \Phi$: (see Equation~\ref{eq:usefulness-adapted})
\For{$\varphi \in \Phi$}
  \State $|LG(\varphi)| \gets 0$, $N_r(\varphi) \gets 0$, $N_m(\varphi) \gets 0$
  \State $S_\varphi \gets \mathrm{NSkills}(\varphi)$ \Comment{this will hold the skills provided by $\varphi$ that are not required}
\EndFor
\For{$g \in G$}
  \State $\mathrm{missing} \gets \emptyset$ \Comment{the set of missing skills}
  \For{$r \in \mathrm{premises}(g)$}
    \If{$B_a \not\models r$}
      \State $\mathrm{missing} \gets \mathrm{missing} \cup \{r\}$
    \EndIf
  \EndFor
  \If{$\mathrm{missing} \neq \emptyset$} \Comment{Skip jobs for which all required skills are already there}
    \For{$\varphi \in \Phi$}
      \State $S_\varphi \gets S_\varphi \setminus \mathrm{premises}(g)$
      \State $\mathrm{filled} \gets \emptyset$ \Comment{the list of required skills provided by $\varphi$}
      \For{$r \in \mathrm{missing}$}
        \If{$\mathrm{NSkills}(\varphi) \models r$}
          \State $\mathrm{filled} \gets \mathrm{filled} \cup \{r\}$
        \EndIf
      \EndFor
      \State $N_r(\varphi) \gets N_r(\varphi) + |\mathrm{filled}|$
      \If{$\mathrm{filled} = \mathrm{missing}$}
        \State $|LG(\varphi)| \gets |LG(\varphi)| + 1$
      \Else
        \State $N_m(\varphi) \gets N_m(\varphi) + |\mathrm{missing} \setminus \mathrm{filled}|$
      \EndIf
    \EndFor
  \EndIf
\EndFor
\For{$\varphi \in \Phi$}
  \State $N_{nr}(\varphi) \gets |S_\varphi|$
\EndFor

\end{algorithmic}
\end{algorithm}

\section{Experimental Evaluation}
\label{expe}
This section presents the evaluation of our approach through a series of experiments designed to assess the quality of the recommendations generated by our method.

\subsection{Experimental Protocol and Material}
\label{protocol}
The documents used in this study were collected from multiple sources and exhibit heterogeneous formats. The first step was to select the relevant information from the following sources:

\begin{itemize}
\item \textbf{Job offers} were obtained from the Luxembourgish Employment Agency (ADEM), accessible via the EURES platform\footnote{\url{https://eures.europa.eu/index_en}} and through its API. Additionally, ADEM provided a CSV file containing a random sample of 2,000 job offers in English from the IT and finance sectors, annotated using its proprietary algorithm. A subset of 35 job offers was manually validated and used as a gold standard for our evaluation tasks. For each offer, a total of 35 skills (the union of the 20 most common skills according to ADEM's algorithm, and the 20 most common according to an early version of the \textbf{DLLM} model). The detailed procedure used for sampling and annotation is reported in ~\cite{SJIAOS_paper}. From the CSV file, we selected the following information: The ID of the job offer, the description of the job position, the list of ESCO URIs generated by the ADEM algorithm.

\item \textbf{Training descriptions} were collected from Luxembourg Digital Learning Hub (DLH)\footnote{\url{https://www.dlh.lu/shop}}. We received a CSV file containing approximately 150 training offers in both English and French. These were annotated with ESCO terms by the DLH team. The information selected are: Training ID, training name, training description, objectives, and learning outcomes. 

\item \textbf{Resumes} were sourced from a publicly available dataset on Kaggle\footnote{\url{https://www.kaggle.com/datasets/snehaanbhawal/resume-dataset}}. The dataset contains over 2,400 resumes across various domains. We selected 119 resumes from the ``Information Technology'' domain for analysis. The following information were selected: Resume ID, Resume string.

\end{itemize}

The first preprocessing step involved reorganizing and harmonizing the data structure across sources. Given that CSV was the most common format, it was adopted as the standard for this work. The reorganized CSV file includes the following key columns: (i) a unique identifier (\texttt{ID}), (ii) a concise description of the item (\texttt{Short\_description}), and, when available, (iii) a metadata field (\texttt{Meta:esco\_skills}) containing a list of ESCO URIs used to annotate the description.

In the case of training descriptions, the full content was often split across several fields, including \texttt{Name}, \texttt{Description}, \texttt{Objectives}, and \texttt{Outcomes}. These were concatenated to produce a unified \texttt{Short\_description}. This issue did not arise with job offers or resumes, which were already presented in a unified format.

\subsubsection{Annotation generation}
\label{annot}

Once the corpus had been harmonized, we generated and validated semantic annotations. The method described in Section~\ref{ke} produced a set of candidate annotations that required evaluation. In this section, we describe how we measure the quality of the annotation process. We rely on two complementary signals: (i) the ESCO URIs supplied by ADEM and DLH; and (ii) the outcome of expert curation (manual revision). The former enables large-scale assessment, while the latter, based on a randomly sampled subset, supports in-depth analysis to diagnose failure modes in the annotation pipeline.

The evaluation protocol comprises:
\begin{itemize}
\item Selecting reference URIs per document, grouped as: (i) URIs from the source datasets; and (ii) URIs obtained via expert annotation (gold standard).
\item Aligning the reference sets with the URIs produced by our approach and computing overlap-based metrics (e.g., precision, recall, and F1) under exact-match criteria.
\item Performing an in-depth error analysis on the false negatives with respect to set (ii) to understand why specific annotations were missed.
\item Reporting findings and feeding them back into the system for iterative improvements to models and heuristics.
\end{itemize}

The main limitations of this evaluation are:
\begin{itemize}
\item Potential annotation noise and bias in the source files. Our analysis of ADEM/DLH annotations revealed substantial variability in precision, reflecting heterogeneous provenance (e.g., human annotators with diverse profiles such as HR specialists, training managers, etc., and automated tagging tools).
\item Limited size of the expert-annotated gold standard. We manually verified a subset of documents to construct a gold standard for job and training descriptions; however, its size is modest (the top 35 skills used to annotate 35 job descriptions, and 20 training descriptions).
\item Lack of hierarchical scoring. We currently compare URIs by exact match and do not exploit the ESCO taxonomy (broader/narrower relations). This excludes ancestor/descendant matches from credit and depresses measured recall under exact-match evaluation.
\item Intentional cap on annotation cardinality per document. Annotations are designed to surface the most salient, specific skills rather than provide an exhaustive list. Over-annotation would increase cognitive load for end users; we therefore prioritize precise, informative terms and avoid overly generic concepts.
\item Precision and clarity of ESCO terms. We use ESCO terms as reference to annotate documents, however we are aware that a single taxonomy cannot cover the entire range of skills. Moreover, the terms used in ESCO are sometimes confusing. For example, the skill/knowledge ``ML (computer programming)'' use an acronym in the labels (in preferred and alternative labels) instead of using the full form of the term ``machine learning''. Matching this skill with our approach is hard, because the acronym is rarely used in the documents, and it is not often associated with computer programming.
\end{itemize}

The results reported here were produced with the support of ADEM and DLH domain experts, who validated annotations using a web-based interface we developed to surface documents, navigate ESCO concepts, and streamline expert feedback.

\subsubsection{Training recommendation}

To streamline our analysis, we focused on job offers, training programs, and resumes within the Information and Communication Technology (ICT) sector and restricted our scope to English, French, and German language contents. For each resume, we calculated the ``usefulness'' (Equation \ref{eq:usefulness-adapted}) of every available training offer relative to the target job offers. These usefulness scores were then used to rank the training offers, resulting in a unique ranking for each resume.

From the ESCO taxonomy, we extracted the more general terms (linked with \textsf{skos:broader}) for use within our logical framework. These terms were searched for using the following SPARQL query:
\begin{quotation}
 \texttt{select ?x ?y where \{ ?x skos:broader ?y . \}}
\end{quotation}

To evaluate our algorithm's effectiveness, we conducted a comparative analysis of two training rankings:
\begin{itemize}
    \item a ranking derived from the classification provided by domain experts, and
    \item a ranking produced based on the outcome of Algorithm \ref{algo}, according to the usefulness score $U$.
\end{itemize}

To mitigate potential biases in the evaluation, we select a subset of randomized job offers, trainings, and resumes. They were combined to create evaluation sets that are independently analyzed by our algorithm and domain experts. In a second step, we actively incorporate experts elicitation as a valuable complement to the evidence provided by the algorithm. It has been widely applied across various scientific disciplines, including education, social sciences, and Human Resources analytics ~\cite{beiderbeck2021preparing,johannink2015future}. We engaged four knowledgeable experts (they are not the authors of this paper) to provide informed judgments and predictions on the issues of interest. Three experts are work psychologists, one has a background in social and management sciences, and all have experience in the field of Human Resources such as recruitment, skills assessment and career development. We considered the number of experts sufficient as experts follow similar foundational models of the underlying science ~\cite{10.1073/pnas.1319946111}. We aimed to gather experts' well-reasoned judgments through a systematic evaluation of all relevant evidence, guided by carefully designed strategies.
The four domain experts were asked to independently evaluate the suitability of each training offer for each candidate-job combination. For each job offer, experts were presented with three candidate resumes and ten training offers. They were instructed to classify each training into one of four following categories: 1) Required, 2) Highly Recommended, 3) Good to Have, and 4) Irrelevant. The algorithm will compute a unique value for the triple, job offer, resume, and training offer (Equation \ref{eq:usefulness-adapted}).

\subsection{Results}

\subsubsection{Generated Annotations: Model Comparison and Quality Assessment}
\label{sec:annotations}

This section provides a detailed analysis of the skills automatically extracted from the document corpus by two distinct models: the fine-tuned \textbf{Sentence-BERT (s-BERT)} method and our proposed \textbf{Context-Aware Disambiguated-LLM (DLLM)} approach. The primary objective is to evaluate their effectiveness in extracting diverse and accurate skill sets. The second part of the section provides a detailed quality report for the implemented extraction algorithm.

\paragraph{Skill Extraction Model Architectures}

The \textbf{DLLM} model represents a novel approach focused on a disambiguation process. It is specifically designed to interpret context and select the most relevant skill terms from a predefined taxonomy, such as the \textbf{ESCO} (European Skills, Competences, Qualifications and Occupations) classification. The core capability of DLLM is handling polysemy and synonyms, ensuring that the extracted skills are not only syntactically present but also semantically correct within the context of the source document (e.g., correctly identifying that ``Python" is a $\mathbf{programming \: language}$).

The \textit{s-BERT} method leverages a fine-tuned Sentence-BERT (s-BERT) model ~\cite{reimers-2020-multilingual-sentence-bert}, a variant of the $\mathbf{BERT}$ architecture optimized for semantic similarity tasks conducted on sentence pairs. The model's primary function is to identify and extract skill-related terms by analyzing the semantic similarity between document text segments (sentences, in this case) and the descriptions of ESCO skills. The model embeds each sentence of every job offer, as well as the description of every ESCO skill. A skill is considered as required by a job offer if its cosine similarity with at least one sentence of the job offer exceeds a critical threshold. The threshold has been identified based on a sample of annotated sentence-skill couples, with the sentences extracted from real job offers in ADEM's database. The threshold has been chosen to maximize the accuracy of a logit model predicting sentence skill requirements based on a single predictor (cosine similarity) ~\cite{SJIAOS_paper}.  

\paragraph{Comparative Evaluation and Performance Metrics}

The performance of the models was assessed using a suite of standard metrics relevant to information extraction tasks:

\begin{itemize}
\item \textbf{Average Annotations per Document}: Measures the density and comprehensiveness of the model's output, indicating the average number of unique skills identified per document. 
\item \textbf{Accuracy for Top Skills}: Focuses on the models' ability to correctly identify the most frequently occurring skills.
\item \textbf{Accuracy for Manual Annotation}: Measures the models' ability to replicate the manually curated gold standard, providing a direct comparison against human expertise. We evaluate the accuracy for the 35 most frequent skills, which provides a high-level overview of the annotation quality.
\end{itemize}

The initial evaluation reveals that both models perform well, with the s-BERT showing a slight performance advantage across the board. The s-BERT model generated an average of 38 annotations per document, while the DLLM produced in average 15 terms per document. This difference is probably due to the fact that the same skill-relevant text segment can be associated to only one ESCO skill by the DLLM model, whereas the s-BERT does not have the same constraint. Therefore, the s-BERT model can identify any number of skills based on the same text sentence. Since some ESCO skills are semantically very similar (e.g. "databases" and "use databases"), s-BERT model returns both terms, making a difference in terms of the amount of extracted skills.

In terms of accuracy, a key metric for this task, the DLLM consistently outperformed s-BERT. For the top 35 most frequent skills, the DLLM achieved an accuracy of $\mathbf{0.686}$, slightly higher than s-BERT’s $\mathbf{0.670}$. Furthermore, when evaluating for an exact match of the skill terms, DLLM reached an accuracy of $\mathbf{0.872}$ while s-BERT’s reached $\mathbf{0.867}$. These results demonstrate the effectiveness of both models in generating relevant annotations, with the DLLM exhibiting a marginally superior ability to correctly identify and phrase skills.

\begin{figure}[ht]
\centering
 \includegraphics[scale=0.4]{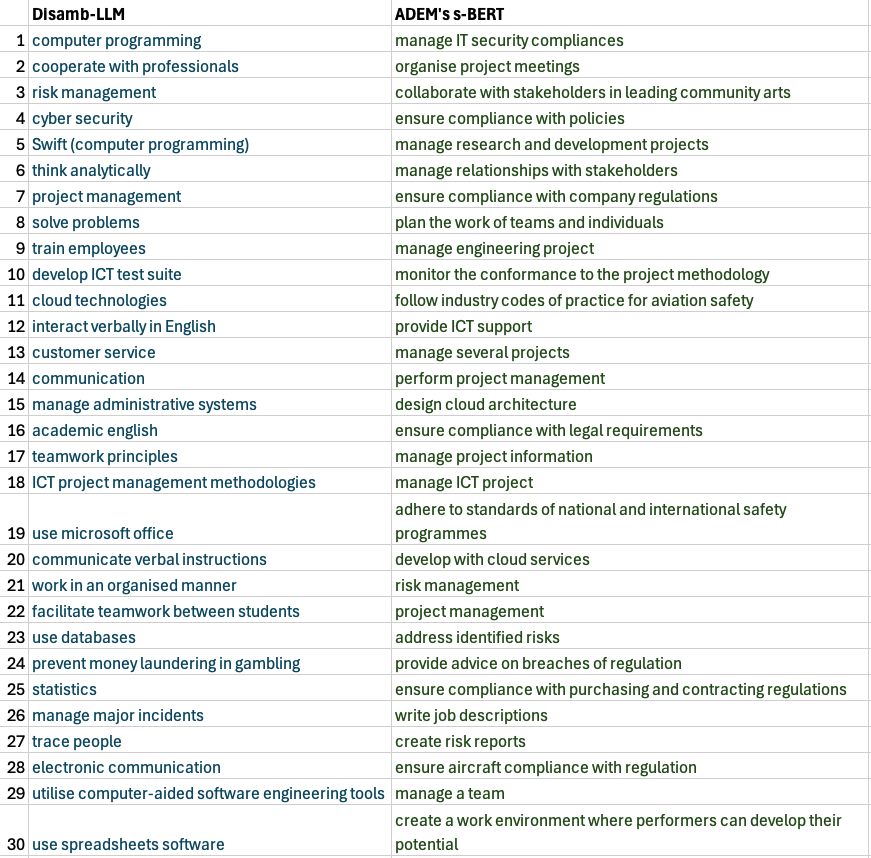}
 \caption{The most frequent terms extracted from the documents (top 30)}
 \label{fig:top30}
\end{figure}

This qualitative analysis of the skills highlights differences in the focus of each model. Figure \ref{fig:top30} illustrates the 30 most frequently extracted terms for both approaches.

\begin{itemize}
\item The skills extracted by s-BERT (e.g.,``manage project'', ``ensure compliance'', and ``plan the work of teams'') tend to be more \textbf{general} and related to administrative and compliance-focused tasks, which are common in the document headers.
\item DLLM extracts a more \textbf{diverse and technical} set of skills, including ``computer programming'', ``cloud technologies'', ``cybersecurity'', and ``use databases''.
\end{itemize}
This qualitative difference highlights that while both models are effective, the DLLM appears to be better at capturing the nuances and technical specificity required for a comprehensive skill annotation task. This is likely due to its disambiguation process, which enables it to distinguish between similar terms in different contexts.

\paragraph{Quality Evaluation of DLLM: User Validation}
\label{sec:quality_report}

This section provides a detailed analysis of the performance of the DLLM based on user validation feedback.

The assessment was based on $\mathbf{161}$ total skill extractions across $\mathbf{15}$ user-validated documents. The methodology, at this stage of the project, primarily centered on $\mathbf{Recall}$ because the validation process focused mainly on identifying and adding ``hard skills" missed by the algorithm, while the algorithm also proposed ``soft skills" which were often not the priority of the human annotators. This focus on maximizing relevant extractions (minimizing $\mathbf{False \: Negatives}$) is reflected in the strong performance: the DLLM achieved a $\mathbf{Recall}$ of $\mathbf{72.60\%}$, demonstrating its ability to find the vast majority of terms required by the users.

Despite strong Recall, the $Precision$ of the DLLM algorithm is $\mathbf{32.92\%}$. This critically low precision is driven by $\mathbf{over \text{-} extraction}$ and $\mathbf{domain \: confusion}$, resulting in a high rate of False Positives. Users explicitly suggested the need to use more precise terms within the same domain of the analyzed text.

\begin{table}[h!]
\centering
\caption{Top 6 False Positives (Skills Rejected by Users)}
\label{tab:fp_analysis}
\begin{tabular}{r c p{3.0cm} p{5.5cm}} 
\toprule
\textbf{Count} & \textbf{Skill} & \textbf{Primary Issue} & \textbf{Justification} \\
\midrule
8 & troubleshoot & Too generic & Found in many documents where specificity was required. \\
5 & install software & Too generic & General term, lacks context specificity. \\
4 & implement a firewall & Too specific & Over-extraction of tool/concept details. \\
4 & use back-up and recovery tools & Tool-specific & Extracted based on tool names, not general skill. \\
3 & prepare bakery products & Wrong domain & \textbf{ESCO disambiguation error} (Non-ICT context extracted). \\
3 & ensure hotel security & Wrong domain & \textbf{ESCO disambiguation error}. \\
\bottomrule
\end{tabular}
\end{table}
The analysis identifies two major issues contributing to low precision: 1) $ESCO \: Disambiguation \: Errors$, where terms are mapped to the wrong domain (e.g., ``bakery products''), and 2) Over-extraction of Generic Skills (e.g., ``troubleshoot,'' ``install software") which lack the specialized technical relevance desired by the user.

\begin{table}[h!]
\centering
\caption{Top Missing Skills (False Negatives)}
\label{tab:fn_analysis}
\begin{tabular}{r p{4.5cm} l} 
\toprule
\textbf{Count} & \textbf{Skill} & \textbf{Domain Focus} \\
\midrule
39 & design computer network & Networking \\
29 & analyse network configuration & Networking \\
16 & domain name service & Networking \\
13 & JavaScript & Web development \\
13 & CSS & Web development \\
9 & MySQL / SQL & Database \\
\bottomrule
\end{tabular}
\end{table}

The majority of missing skills are specific technical terms and technologies (\textbf{JavaScript}, \textbf{SQL}) and complex $\mathbf{verb \text{-} noun \: combinations}$ (e.g., ``design network''). These omissions suggest that while the model has broad coverage, it indicates gaps in the model's recognition of specialized technical vocabulary or failure in accurately mapping certain domain-specific phrases to canonical ESCO terms.

Finally, DLLM demonstrates strong capacity for broad skill capture ($\mathbf{Recall > 70\%}$), but its operational utility is currently severely limited by low $\mathbf{Precision}$ ($\mathbf{32.92\%}$). The main take away from these experiments is that the algorithm requires focused refinement to filter irrelevant extractions and increase the specificity of its output.

To address the identified root causes, we are working on the following corrective actions:
\begin{itemize}
    \item \textbf{Prompt Engineering (LLM)}: Improve the prompt for the LLM by providing clear examples of both good and bad skill extractions, thereby teaching the model the desired level of abstraction and specificity.
    \item \textbf{Domain Constraint}: Utilize $ISCO \: groups$ (International Standard Classification of Occupations) to limit the search space for ESCO terms, significantly reducing the likelihood of cross-domain disambiguation errors (e.g., ``bakery products'').
    \item \textbf{Specificity Refinement}: Explore $ESCO \: hierarchies$ to select more specific terms instead of high-level ones, addressing the ``Too Generic'' False Positives.
    \item \textbf{User Control}: Provide the user with the option of extracting only hard skills or all skills (hard and soft), allowing the user to adapt the system's output to the immediate validation goal.
\end{itemize}

\subsection{Recommendation system's performance analysis}
\label{sec:results_analysis}

The evaluation was conducted on 72 training-candidate-job pairs that received algorithmic scores, using the established $Human \: top \text{-} 4$ vs. $Algorithm \: top \text{-} 2$ agreement criterion. The primary goal was to measure the extent to which the algorithmic recommendations align with the consensus of domain experts.

\paragraph{Inter-Evaluator Reliability}
A prerequisite for validating the algorithm is establishing the reliability of the human ground truth. The inter-evaluator reliability, shown in Table \ref{tab:reliability}, demonstrates a high level of consensus among the four domain experts.

\begin{table}[h]
\centering
\caption{Inter-Evaluator Agreement Statistics (N=162)}
\label{tab:reliability}
\begin{tabular}{cccl}
\toprule
\textbf{Agreement Level} & \textbf{Count} & \textbf{\%} & \textbf{Description} \\
\midrule
\textbf{Full} & 51 & 31.5\% & All 4 evaluators gave the same rating \\
\textbf{High} & 56 & 34.6\% & Standard deviation ($\mathbf{Std \: dev}$) $\le 0.9$ \\
\textbf{Medium} & 32 & 19.8\% & $0.9 < \mathbf{Std \: dev} \le 1.2$ \\
\textbf{Low} & 23 & 14.2\% & $\mathbf{Std \: dev} > 1.2$ \\
\bottomrule
\end{tabular}
\end{table}

Experts agreed strongly ($\mathbf{Full + High + Medium}$) in $\mathbf{85.9\%}$ ($31.5\% + 34.6\% + 19.8\%$) of cases. This strong consensus is critical as it validates the evaluation task criteria and confirms that the failures observed in the algorithm are due to limitations in the model itself, not inconsistencies in the established $ground \: truth$.

\paragraph{Binary Classification Performance}
The agreement criterion transforms the ranking task into a binary classification problem where the algorithm predicts a training is ``Relevant'' ($Top \text{-} 2$) or ``Irrelevant'' ($Bottom \text{-} 2$). The results are summarized in the confusion matrix in Table \ref{tab:confusion}.

\begin{table}[h]
\centering
\caption{Binary Classification (Confusion Matrix) Results}
\label{tab:confusion}
\begin{tabular}{lccc}
\toprule
 & \multicolumn{2}{c}{\textbf{Algorithm Prediction}} & \\
\cmidrule(lr){2-3}
\textbf{Expert-Assigned Status} & \textbf{Top-2 (Relevant)} & \textbf{Bottom-2 (Irrelevant)} & \textbf{Total} \\
\midrule
\textbf{Top-4 (Relevant)} & $\mathbf{36}$ (True Positives, $\mathbf{TP}$) & $\mathbf{10}$ (False Negatives, $\mathbf{FN}$) & 46 \\
\textbf{Bottom-4 (Irrelevant)} & $\mathbf{18}$ (False Positives, $\mathbf{FP}$) & $\mathbf{8}$ (True Negatives, $\mathbf{TN}$) & 26 \\
\textbf{Total} & 54 & 18 & 72 \\
\bottomrule
\end{tabular}
\end{table}

Based on this matrix, the core performance metrics are derived and presented in Table \ref{tab:metrics}.
\begin{table}[h]
\centering
\caption{Key Performance Metrics}
\label{tab:metrics}
\begin{tabular}{lcl p{5.5cm}}
\toprule
\textbf{Metric} & \textbf{Score} & & \textbf{Interpretation} \\
\midrule
\textbf{Accuracy} & $\mathbf{61.11\%}$ & & Overall correctness of the model's predictions. \\
\textbf{Precision} & $\mathbf{66.67\%}$ & & Of the trainings the algorithm recommended ($\mathbf{Top \text{-} 2}$), $67\%$ were truly relevant. \\
\textbf{Recall} & $\mathbf{78.26\%}$ & & The algorithm successfully captured $78\%$ of all relevant trainings ($\mathbf{Top \text{-} 4}$) identified by experts. \\
\textbf{F1-Score} & $\mathbf{72.00\%}$ & & Harmonic mean of Precision and Recall. \\
\textbf{Top-2 Overlap} & $\mathbf{66.67\%}$ & & Synonym for Precision in this context. \\
\bottomrule
\end{tabular}
\end{table}

The resulting $\mathbf{F1 \text{-} Score}$ of $\mathbf{72.00\%}$ confirms the algorithm's overall effectiveness. The high $\mathbf{Recall}$ ($\mathbf{78.26\%}$) indicates that the model is effective at identifying most of the truly valuable trainings, while the $\mathbf{Precision}$ ($\mathbf{66.67\%}$) suggests users can trust that two out of three of the top recommendations will be relevant.

\paragraph{Ranking Quality (NDCG)}
Beyond binary relevance, we assessed the quality of the ranked list using the Normalized Discounted Cumulative Gain (NDCG), which accounts for the position of relevant items. Higher ranks for more relevant items yield a higher score. 

\begin{table}[h]
\centering
\caption{Normalized Discounted Cumulative Gain (NDCG) Results}
\label{tab:ndcg}
\begin{tabular}{ccccc}
\toprule
\textbf{K} & \textbf{Mean NDCG} & \textbf{Median NDCG} & \textbf{Status} \\
\midrule
@1 & 0.5632 & 0.5163 & Fair \\
@2 & 0.5726 & 0.6312 & Fair \\
@3 & 0.5748 & 0.6796 & Fair \\
@4 & 0.5928 & 0.7192 & \textbf{Good} \\
\bottomrule
\end{tabular}
\end{table}

The median $\mathbf{NDCG@4}$ of $\mathbf{0.72}$ is considered a strong result in recommendation system literature. This indicates that for at least half of the evaluated (CV, job) pairs, the algorithm's ranked list is highly effective in placing the most relevant trainings in the top positions. The slightly lower mean values suggest that a few outlier pairs perform poorly, pulling the average down.

\paragraph{Error Analysis and Root Cause Identification}
A detailed analysis of the $\mathbf{28}$ error cases (False Positives and False Negatives) reveals specific patterns that point toward key limitations in the current feature engineering.

\subparagraph{False Positives (FP): 18 Cases (33\% of algorithm's Top-2)}
These cases occur when the algorithm predicts ``Relevant'' ($Top \text{-} 2$) but the experts deem ``Irrelevant'' ($Bottom \text{-} 4$).
\begin{itemize}
    \item \textbf{Top Offender}: The training \textbf{``DLT for Banking''} generated 4 FP cases. The algorithm assigned its highest utility score ($0.048$) despite poor human ratings ($3.25 \text{-} 4.00$, where 4=not needed).
    \item \textbf{Secondary Offender}: \textbf{``Introduction à la programmation avec Python''} contributed additional FP cases.
\end{itemize}
\noindent\textbf{Root Cause}: The algorithm appears to **overvalue** simple keyword matches (e.g., ``banking,'' ``blockchain,'' ``digital'') derived from ESCO terms without sufficient context, such as the candidate's actual proficiency level or the target job's specialization depth. The training may be too basic or tangential to the specific job/candidate need.

\subparagraph{False Negatives (FN): 10 Cases (22\% of human's Top-4)}
These cases occur when the **Experts deem Relevant** ($\mathbf{Top \text{-} 4}$) but the **Algorithm predicts Irrelevant** ($\mathbf{Bottom \text{-} 2}$).
\begin{itemize}
    \item \textbf{Top Offender}: The training \textbf{"Microsoft Azure Fundamentals"} was involved in 5 out of the 10 FN cases. Experts consistently ranked this cloud skill highly ($m_{rnk} = 2 \text{-} 4$) while the algorithm failed to assign a sufficiently high usefulness score ($\mathbf{U}$).
\end{itemize}
\noindent\textbf{Root Cause}: The feature weights in the algorithm appear to ``undervalue'' certain high-demand, foundational infrastructure and cloud competencies, such as Azure skills, that domain experts implicitly recognize as highly relevant for career development in ICT roles.

The principal finding of this evaluation is that the algorithm achieves a strong baseline performance ($F1 \text{-} Score \: of \: 72.00\%$) in the challenging task of lifelong-learning pathway recommendation. However, the systematic errors identified in the Root Cause Analysis, particularly the over-reliance on simple keyword alignment leading to False Positives and the undervaluation of crucial domain-specific skills (like cloud infrastructure) leading to False Negatives, indicate clear directions for future feature engineering and model refinement.

\section{Conclusion}
\label{conc}
This work introduces a novel AI-driven approach to supporting lifelong learning through an intelligent recommender system that identifies individual skill gaps and suggests relevant training opportunities. The proposed hybrid architecture combines the linguistic and semantic capabilities of large language models (LLMs) for text analysis and annotation with the transparency and interpretability of symbolic AI for structured skill matching and reasoning. By processing candidate resumes, target job descriptions, and available training programs, the system delivers actionable insights, including comprehensive skill assessments, precise gap identification, and curated training recommendations tailored to individual learning trajectories.

The current implementation achieves encouraging performance, with a 63\% precision rate in recommending suitable training opportunities when available. Ongoing efforts focus on improving annotation accuracy through refined LLM prompting strategies, integration of retrieval-augmented generation (RAG) for enhanced domain knowledge, and the development of expert elicitation protocols to iteratively validate results.

Future research will extend the system’s contextual understanding by incorporating more intricate and implicit skill relationships derived from individuals’ occupational histories. A major direction will involve advancing the contextualisation and evolution of ESCO itself enabling dynamic updates, cross-domain expansions, and richer semantic interconnections that reflect emerging skills and changing professional contexts 
By aligning the recommender with an evolving and context-aware ESCO framework, the system will progressively enhance its capacity to deliver highly personalized, accurate, and forward-looking skill development recommendations, thus empowering individuals to adapt effectively to the continuously transforming labor market. 

As a limitation of this work, we only used gpt-4.1-mini for the evaluation of the DLLM approach. The goal was to validate the approach and not to benchmark models. New LLM models are being regularly published. By using more powerful LLMs with our approach, we expect that the quality and quantity of the extracted skills will increase over time. We will also work on fine-tuning a small language model to evaluate if we can achieve better results with task-dedicated models.


\bibliographystyle{ACM-Reference-Format}
\bibliography{References}

\end{document}